\documentclass[trackchanges]{aastex701}

\usepackage{comment}
\usepackage{wrapfig}
\usepackage{graphicx}

\defcitealias{IceCubeCorrectedError2024GCN}{IceCube Collaboration 2024}

\newcommand{\neu}{IceCube-240105A}
\newcommand{\src}{PKS 0446+11}
\newcommand{\g}{$\gamma$-ray}

\begin{document}

\title{VERITAS observations of blazar PKS 0446+11 coincident with astrophysical neutrino candidate IceCube-240105A}


\author[0000-0003-2098-170X]{W.~Benbow}
\affiliation{Center for Astrophysics $|$ Harvard \& Smithsonian, Cambridge, MA 02138, USA}
\email{wbenbow@cfa.harvard.edu}

\author[0009-0008-1656-4907]{N.~R.~Bond}
\affiliation{School of Physics, University College Dublin, Belfield, Dublin 4, Ireland}
\email{nicola.bond@ucdconnect.ie}

\author[0009-0001-5719-936X]{Y.~Chen}
\affiliation{Department of Physics and Astronomy, University of California, Los Angeles, CA 90095, USA}
\email{ychen@astro.ucla.edu}

\author{N.~B.Y.~Chin}
\affiliation{Department of Physics and Astronomy, University of Utah, Salt Lake City, UT 84112, USA}
\email{u1552776@utah.edu}

\author[0000-0001-5811-9678]{J.~L.~Christiansen}
\affiliation{Physics Department, California Polytechnic State University, San Luis Obispo, CA 94307, USA}
\email{jlchrist@calpoly.edu}

\author{A.~J.~Chromey}
\affiliation{Center for Astrophysics $|$ Harvard \& Smithsonian, Cambridge, MA 02138, USA}
\email{alisha.chromey@cfa.harvard.edu}

\author{J.~Clauss}
\affiliation{Department of Physics and Astronomy and the Bartol Research Institute, University of Delaware, Newark, DE 19716, USA}
\email{jclauss@udel.edu}

\author[0000-0003-1716-4119]{A.~Duerr}
\affiliation{Department of Physics and Astronomy, University of Utah, Salt Lake City, UT 84112, USA}
\email{a.duerr@utah.edu}

\author[0000-0002-1853-863X]{M.~Errando}
\affiliation{Department of Physics, Washington University, St. Louis, MO 63130, USA}
\email{errando@wustl.edu}

\author{M.~Escobar~Godoy}
\affiliation{Santa Cruz Institute for Particle Physics and Department of Physics, University of California, Santa Cruz, CA 95064, USA}
\email{mescob11@ucsc.edu}

\author[0000-0002-4131-655X]{J.~Escudero~Pedrosa}
\affiliation{Center for Astrophysics $|$ Harvard \& Smithsonian, Cambridge, MA 02138, USA}
\email{juan.escuderopedrosa@cfa.harvard.edu}

\author[0000-0001-6674-4238]{Q.~Feng}
\affiliation{Department of Physics and Astronomy, University of Utah, Salt Lake City, UT 84112, USA}
\email{qi.feng@utah.edu}

\author[0000-0002-2636-4756]{S.~Filbert}
\affiliation{Department of Physics and Astronomy, University of Utah, Salt Lake City, UT 84112, USA}
\email[show]{simon.filbert@utah.edu}

\author[0000-0002-1067-8558]{L.~Fortson}
\affiliation{School of Physics and Astronomy, University of Minnesota, Minneapolis, MN 55455, USA}
\email{lfortson@umn.edu}

\author[0000-0003-1614-1273]{A.~Furniss}
\affiliation{Santa Cruz Institute for Particle Physics and Department of Physics, University of California, Santa Cruz, CA 95064, USA}
\email{afurniss@ucsc.edu}

\author[0000-0002-0109-4737]{W.~Hanlon}
\affiliation{Center for Astrophysics $|$ Harvard \& Smithsonian, Cambridge, MA 02138, USA}
\email{whanlon@cfa.harvard.edu}

\author[0000-0003-3878-1677]{O.~Hervet}
\affiliation{Santa Cruz Institute for Particle Physics and Department of Physics, University of California, Santa Cruz, CA 95064, USA}
\email{ohervet@ucsc.edu}

\author[0000-0001-6951-2299]{C.~E.~Hinrichs}
\affiliation{Center for Astrophysics $|$ Harvard \& Smithsonian, Cambridge, MA 02138, USA and Department of Physics and Astronomy, Dartmouth College, 6127 Wilder Laboratory, Hanover, NH 03755 USA}
\email{claire.hinrichs@cfa.harvard.edu}

\author[0000-0002-6833-0474]
{J.~Holder}
\affiliation{Department of Physics and Astronomy and the Bartol Research Institute, University of Delaware, Newark, DE 19716, USA}
\email{jholder@udel.edu}

\author[0000-0002-1432-7771]{T.~B.~Humensky}
\affiliation{Department of Physics, University of Maryland, College Park, MD, USA and NASA GSFC, Greenbelt, MD 20771, USA}
\email{humensky@umd.edu}

\author[0000-0002-1089-1754]{W.~Jin}
\affiliation{Department of Physics and Astronomy, University of California, Los Angeles, CA 90095, USA}
\email{wjin@astro.ucla.edu}

\author{M.~Kertzman}
\affiliation{Department of Physics and Astronomy, DePauw University, Greencastle, IN 46135-0037, USA}
\email{kertzman@depauw.edu}

\author[0000-0003-4785-0101]{D.~Kieda}
\affiliation{Department of Physics and Astronomy, University of Utah, Salt Lake City, UT 84112, USA}
\email{dave.kieda@utah.edu}

\author[0000-0002-4289-7106]{N.~Korzoun}
\affiliation{Fakult\"at f\"ur Physik \& Astronomie, Ruhr-Universit\"at Bochum, D-44780 Bochum, Germany}
\email{nkorzoun@udel.edu}

\author{S.~Kundu}
\affiliation{Department of Physics and Astronomy, University of Alabama, Tuscaloosa, AL 35487, USA}
\email{skundu2@crimson.ua.edu}

\author[0000-0003-4641-4201]{M.~J.~Lang}
\affiliation{School of Natural Sciences, University of Galway, University Road, Galway, H91 TK33, Ireland}
\email{mark.lang@universityofgalway.ie}

\author[0000-0003-3802-1619]{M.~Lundy}
\affiliation{Columbia Astrophysics Laboratory, Columbia University, New York, NY 10027, USA}
\email{matthew.lundy@mail.mcgill.ca}

\author[0000-0001-9868-4700]{G.~Maier}
\affiliation{DESY, Platanenallee 6, 15738 Zeuthen, Germany}
\email{gernot.maier@desy.de}

\author{M.~R.~Martin}
\affiliation{Department of Physics and Astronomy, University of Utah, Salt Lake City, UT 84112, USA}
\email{mi.martin@utah.edu}

\author[0000-0002-1499-2667]{P.~Moriarty}
\affiliation{School of Natural Sciences, University of Galway, University Road, Galway, H91 TK33, Ireland}
\email{pmoriarty0@gmail.com}

\author[0000-0002-3223-0754]{R.~Mukherjee}
\affiliation{Department of Physics and Astronomy, Barnard College, Columbia University, NY 10027, USA}
\email{rm34@columbia.edu}

\author[0000-0002-6121-3443]{W.~Ning}
\affiliation{Department of Physics and Astronomy, University of California, Los Angeles, CA 90095, USA}
\email{wning@astro.ucla.edu}

\author[0000-0002-4837-5253]{R.~A.~Ong}
\affiliation{Department of Physics and Astronomy, University of California, Los Angeles, CA 90095, USA}
\email{rene@astro.ucla.edu}

\author[0000-0003-3820-0887]{A.~Pandey}
\affiliation{Department of Physics and Astronomy, University of Utah, Salt Lake City, UT 84112, USA}
\email{u6059187@utah.edu}

\author[0000-0001-7861-1707]{M.~Pohl}
\affiliation{Institute of Physics and Astronomy, University of Potsdam, 14476 Potsdam-Golm, Germany and DESY, Platanenallee 6, 15738 Zeuthen, Germany}
\email{martin.pohl@uni-potsdam.de}

\author{J.~Quinn}
\affiliation{School of Physics, University College Dublin, Belfield, Dublin 4, Ireland}
\email{john.quinn@ucd.ie}

\author[0000-0002-5104-5263]{P.~L.~Rabinowitz}
\affiliation{Department of Physics, Washington University, St. Louis, MO 63130, USA}
\email{p.l.rabinowitz@wustl.edu}

\author[0000-0002-5351-3323]{K.~Ragan}
\affiliation{Physics Department, McGill University, Montreal, QC H3A 2T8, Canada}
\email{ragan@physics.mcgill.ca}

\author{P.~T.~Reynolds}
\affiliation{Department of Physical Sciences, Munster Technological University, Bishopstown, Cork, T12 P928, Ireland}
\email{josh.reynolds@mtu.ie}

\author{E.~Roache}
\affiliation{Center for Astrophysics $|$ Harvard \& Smithsonian, Cambridge, MA 02138, USA}
\email{eroache@cfa.harvard.edu}

\author[0000-0003-1387-8915]{I.~Sadeh}
\affiliation{DESY, Platanenallee 6, 15738 Zeuthen, Germany}
\email{iftach.sadeh@desy.de}

\author{A.~C.~Sadun}
\affiliation{Department of Physics, University of Colorado Denver, Campus Box 157, P.O. Box 173364, Denver CO 80217, USA}
\email{asadun@carbon.cudenver.edu}

\author[0000-0002-3171-5039]{L.~Saha}
\affiliation{Center for Astrophysics $|$ Harvard \& Smithsonian, Cambridge, MA 02138, USA}
\email{lab.saha@cfa.harvard.edu}

\author[0009-0000-0295-8800]{H.~Salzmann}
\affiliation{Santa Cruz Institute for Particle Physics and Department of Physics, University of California, Santa Cruz, CA 95064, USA}
\email{hesalzma@ucsc.edu}

\author{M.~Santander}
\affiliation{Department of Physics and Astronomy, University of Alabama, Tuscaloosa, AL 35487, USA}
\email{jmsantander@ua.edu}

\author{G.~H.~Sembroski}
\affiliation{Department of Physics and Astronomy, Purdue University, West Lafayette, IN 47907, USA}
\email{sembrosk@physics.purdue.edu}

\author[0009-0001-7651-6762]{J.~V.~Tucci}
\affiliation{Department of Physics, Indiana University Indianapolis, Indianapolis, Indiana 46202, USA}
\email{jtucci@iu.edu}\

\author[0000-0003-2740-9714]{D.~A.~Williams}
\affiliation{Santa Cruz Institute for Particle Physics and Department of Physics, University of California, Santa Cruz, CA 95064, USA}
\email{daw@ucsc.edu}

\author[0000-0002-2730-2733]{S.~L.~Wong}
\affiliation{Physics Department, McGill University, Montreal, QC H3A 2T8, Canada}
\email{samantha.wong2@mail.mcgill.ca}

\author{T.~Yoshikoshi}
\affiliation{Institute for Cosmic Ray Research, University of Tokyo, 5-1-5, Kashiwa-no-ha, Kashiwa, Chiba 277-8582, Japan}
\email{tyoshiko@icrr.u-tokyo.ac.jp}

\begin{abstract}
We report on VERITAS observations of the \neu{} region and the nearby flaring blazar \src{}. No significant \g{} excess was observed in the direction of \src{} during 5.6 hours of VERITAS observations on 6, 11, and 12 January 2024 following the \neu{} event. We report 
\g{} flux upper limits for \src.
\end{abstract}


\section{Introduction} \label{sec:intro}
The isotropic arrival direction of high-energy neutrinos (${\gtrsim}100$ TeV) observed by IceCube suggests an extragalactic origin \citep{Abbasi2024_astroNeutrino}. Neutrinos are a byproduct of hadronic interactions; unambiguous identification of high-energy neutrino sources would reveal accelerators of 
cosmic-ray hadrons beyond the Milky Way. $\gamma$ rays are produced 
by the same hadronic interactions, making them an invaluable electromagnetic messenger in the search for astrophysical neutrino sources. Blazars, active galactic nuclei (AGN) with relativistic jets pointed at Earth, are efficient charged particle accelerators and promising candidates for astrophysical neutrino production. 

On 5 January 2024, the IceCube Neutrino Observatory released a General Coordinates Network (GCN) alert for an astrophysical neutrino candidate, \neu~\citepalias{IceCubeCorrectedError2024GCN}. The track-like neutrino event was reconstructed with an energy of 109 TeV and a 90\% containment radius of $1.19^\circ$~\citepalias{IceCubeCorrectedError2024GCN}. The probability of \neu{} being astrophysical in origin was estimated as $30\%$, making it a ``bronze'' event \citep{Aartsen2017_alertSystem}, with 2.6 such neutrinos expected from the atmospheric neutrino background per year~\citepalias{IceCubeCorrectedError2024GCN}. 


The high redshift 
\citep[z=2.15;][]{Shaw2012} flat-spectrum radio quasar (FSRQ) \src, lies within the 90\% containment region of \neu. \src{} is located $0.4^\circ$ away from the best-fit arrival direction of \neu. \src{} was observed in a flaring state across the electromagnetic spectrum during the time of the \neu{} arrival 
~\citep[e.g.][]{Fermi2024ATel,NuSTAR2024ATel, Swift2024ATel,MOJAVE2024ATel}. The historical flaring observed by Fermi-LAT triggered target-of-opportunity observations of \src{} by NuSTAR, Swift, and the Very Energetic Radiation Imaging Telescope Array System (VERITAS).

\section{Observations and Analysis} 
The VERITAS observatory is composed of four 12-meter imaging atmospheric Cherenkov telescopes (IACTs) located in southern Arizona \citep[31$^\circ$40'30"N 110$^\circ$57'07"W, 1.3 km a.s.l.;][]{Park2015}. The array has a ${\sim}0.15^\circ$ angular resolution and is sensitive to $\gamma$ rays between 85 GeV and 30 TeV with 20\% energy resolution. Following the 5 January 2024 GCN alert, VERITAS observed the \neu{} region for 190 minutes on 6 January 2024. 
159 minutes of usable data remained after applying data selection criteria (cuts) for weather. Observations of the \neu{} region were taken with $0.7^\circ$ wobble from the best-reconstructed arrival direction of \neu~\citepalias{IceCubeCorrectedError2024GCN} to characterize the background of $\gamma$-like events. 
Following observations of the \neu{} region, VERITAS observed \src{} simultaneously with NuSTAR and Swift-XRT 
as part of a neutrino follow-up program. 
VERITAS observed \src{} for 90 minutes on 11 January and 85 minutes on 12 January 2024 giving an additional 175 minutes of usable \g{} data. The targeted observations were taken with $0.5^\circ$ wobble from the position of \src{} under good observing conditions, so no weather cuts were necessary. 

VERITAS data from the three observation periods were analyzed jointly using a maximum-likelihood shower-image template reconstruction described in~\citet[][]{Christiansen2017}. We used cuts optimized for lower-energy \g{} events and sources with a photon index between 3.5 and 4.0~\citep[soft cuts; ][]{Christiansen2017, Park2015}. The results were verified using an independent analysis software described in \citet[][]{Maier2024}. Significances were calculated using the method described in~\cite{LiMa1983}.

\begin{figure*}
  \centering
  \includegraphics[width=0.95\textwidth]{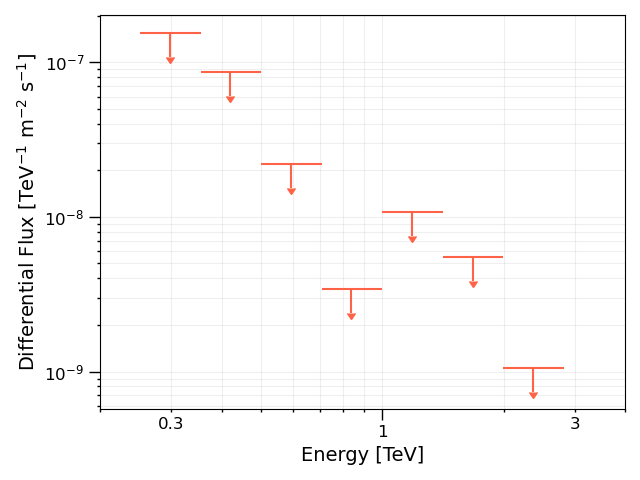}
  \caption{Upper limits ($99\%$ C.L.) on the differential \g{} flux of \src{} for VERITAS observations in January 2024.}
  \label{fig:diff_spec}
\end{figure*}

\section{Results} 

For the combined observation, 200 $\gamma$-like events were observed in a $0.1^\circ$ region surrounding \src{} (signal region) and 2505 events were observed in the background regions. We calculated a statistical significance of -0.27 standard deviations using the signal and background region counts and the ratio of their exposure times, number of regions, and acceptances \citep[$\alpha$=0.0782;][]{LiMa1983}. The negative significance indicates fewer $\gamma$-like events from the source region than expected compared to the background. 
The excess rate of $\gamma$-like events was $-0.01\pm0.05\ \gamma/\text{s}$ after correcting for the instrument deadtime from signal processing. 
Differential flux upper limits were estimated using a photon index of -4. At 0.2 TeV, the differential flux upper limit is $3.9\times10^{-7}$ TeV$^{-1}$ m$^{-2}$ s$^{-1}$. The integral flux upper limit between 0.2 and 30 TeV is $2.6\times10^{-8}$ m$^{-2}$ s$^{-1}$. Spectral upper limits from the VERITAS analysis are shown in Figure \ref{fig:diff_spec}. Upper limits are reported at the 99\% confidence level.

Photons in the VERITAS sensitivity range ($85 \text{ GeV to }30 \text{ TeV}$) are heavily obscured via $\gamma-\gamma$ absorption by the extragalactic background light \citep[EBL; e.g.][]{Franceschini2017} during propagation from z=2.15. 
Although no TeV sources have been detected beyond $z=1.1$ so far, mechanisms have been proposed to allow $\gamma$ rays from higher redshift sources to propagate to Earth via, e.g., coupling to axion-like particles and Lorentz-invariance violation \citep{Troitsky2017, Abdalla2018_LIV}.

Prompt follow-up observations by IACTs, such as VERITAS, can constrain \g{} emission co-produced with neutrinos in hadronic interactions and probe the environment photon density. VERITAS continues to observe astrophysical neutrino candidates from IceCube and their potential electromagnetic counterparts. For more information on the VERITAS multi-messenger program and recent results from other IACTs, see e.g. \cite{Santander2019_mma} and \cite{PrompNeutrino2026}

\begin{acknowledgments}

This research is supported by grants from the U.S. Department of Energy Office of Science, the U.S. National Science Foundation and the Smithsonian Institution, by NSERC in Canada, and by the Helmholtz Association in Germany. This research used resources provided by the Open Science Grid, which is supported by the National Science Foundation and the U.S. Department of Energy's Office of Science, and resources of the National Energy Research Scientific Computing Center (NERSC), a U.S. Department of Energy Office of Science User Facility operated under Contract No. DE-AC02-05CH11231. We acknowledge the excellent work of the technical support staff at the Smithsonian Astrophysical Observatory’s Fred Lawrence Whipple Observatory and at the collaborating institutions in the construction and operation of VERITAS.

This work was supported in part by NASA grants 80NSSC25K7948, 80NSSC24K0700, 80NSSC22K0573, 80NSSC22K1515, 80NSSC22K0950 
and NSF grant PHY-2411860. 

\end{acknowledgments}

\bibliography{pks0446_VTSnote}{}
\bibliographystyle{aasjournalv7}

\end{document}